\documentclass[10pt,twocolumn]{article}
\usepackage[utf8]{inputenc}
\usepackage{amsmath,amssymb,amsfonts}
\usepackage{geometry}
\usepackage{xcolor}
\usepackage{graphicx}
\usepackage{microtype}
\usepackage[numbers,sort&compress]{natbib}
\graphicspath{{figures/}}

\title{Optical sectioning by thresholded Dynamic Speckle Imaging}

\author{
Jian Sun$^{1}$, Jianfei Fang$^{1}$, Assia Benachir$^{2}$, Lilian Magermans$^{2}$, Yuyang Shui$^{1}$, \\
Anne Sentenac$^{2}$, Hervé Rigneault$^{2}$ and Marc Guillon$^{1, 3, *}$\\
\small $^{1}$Saints-Pères Paris Institute for Neurosciences, Université Paris Cité, CNRS, 75006 Paris, France\\
\small $^{2}$Institut Fresnel, Aix Marseille Université, CNRS, Centrale Med, Marseille, France\\
\small $^{3}$Institut Langevin, ESPCI Paris, Université PSL, CNRS, 75005 Paris, France\\
\small $^{*}$\texttt{marc.guillon@u-paris.fr}
}

\date{\today}
\usepackage[
    colorlinks=true,
    linkcolor=blue,
    citecolor=blue,
    urlcolor=blue
]{hyperref}

\renewenvironment{abstract}
  {\par\begingroup\bfseries\noindent\ignorespaces}
  {\par\endgroup\vspace{\baselineskip}}

\begin{document}
\maketitle

\begin{abstract}
Revealing fine three-dimensional structures in thick samples requires suppressing the out-of-focus fluorescence. 
The efficiency of optical sectioning is given by the asymptotic decay law with the axial distance $z$. 
Dynamic speckle illumination (DSI), a straightforward solution compatible with conventional wide-field microscopes, yields a power law response, like many other techniques. These slowly decaying tails leave substantial residual background, limiting the image contrast achievable with this approach.  Here, we demonstrate both theoretically and experimentally that a simple post-processing thresholding to DSI data switches the axial response into a much faster Gaussian decaying profile.
\end{abstract}

In conventional wide-field fluorescence microscopy, out-of-focus fluorescence from thick samples reduces image contrast and obscures fine in-focus structures against a blurred background. Optical sectioning techniques provide depth selectivity by suppressing out-of-focus contributions~\cite{Conchello_NM_2005,Mertz_NM_2011,Zhang_LSA_2025}.
Light-sheet fluorescence microscopy (LSFM), encompassing implementations such as orthogonal-plane fluorescence optical sectioning (OPFOS)~\cite{Voie_JM_1993}, selective plane illumination microscopy (SPIM)~\cite{Vladimirov_NC_2024}, and ultramicroscopy~\cite{Pende_NC_2018}, confines excitation near the detection focal plane while enabling camera-based imaging~\cite{Power_NM_2017,Stelzer_NRMP_2021}. This selective excitation suppresses out-of-focus fluorescence according to the rapidly decaying, Gaussian-like sheet envelope, while reducing photobleaching and phototoxicity. However, light-sheet excitation demands more complex optical geometries, and imposes constraints all at once on optical access and sample size, transparency and mounting~\cite{Power_NM_2017,Stelzer_NRMP_2021}. Moreover, light scattering by the sample degrades the Gaussian decaying sectioning profile. 
For this reason, the most common techniques used when optical sectioning is needed are point scanning techniques, namely, confocal and multiphoton excitation microscopies. They provide axial signal reduction following a Lorentzian profile ($\sim 1/z^2$) for $z\to+\infty$~\cite{Conchello_NM_2005,Denk_Science_1990}. 

Conveniently, optical sectioning can also be obtained with a standard single-objective epi-fluorescence geometry using structured illumination~\cite{Mertz_NM_2011}. Neil \textit{et al.} demonstrated fluorescence sectioning using phase-shifted interference fringes, with their approximate model predicting a $\sim 1/z^{3/2}$ axial-response envelope~\cite{Neil_OC_1998}. Recently, some techniques proposed to confine fringe modulation in the vicinity of the focal plane, either using partially coherent light~\cite{Li_LPR_2025,Wen_OL_2026} or using photo-activable dyes in a SPIM configuration~\cite{Temma_NM_2024}. Dynamic speckle illumination (DSI) provides a simple alternative. In DSI, a post-processing step is applied to fluorescence images generated by random speckle illumination~\cite{Mertz_OL_2005,Mertz_OE_2006}, yielding a ``sub-Lorentzian'' sectioning capability (square root of a Lorentzian profile) scaling as $\sim 1/z$~\cite{Mertz_OL_2005}, just like line-scanning microscopy techniques~\cite{Wolleschensky_JBO_2006}. Illuminating with scanned speckles rather than random speckles improves the power-law into $\sim 1/z^{3/2}$~\cite{Mertz_OE_2006}. The same improvement can also be obtained from random speckle illumination by including spatial wavelet filtering in the post-processing step~\cite{Mertz_OL_2007}. This filtering step reduces the slowly-decaying contributions of low-spatial-frequency fluctuations of defocused planes to the image estimator.

Here, we propose an alternative post-processing strategy for random DSI consisting of thresholding fluorescence image differences. We process data considering both the $L_1$ and $L_2$ norms. We show that a non-zero relative threshold singularly changes the axial response from a sub-Lorentzian to a Gaussian profile, so considerably improving sectioning performances. We establish this result theoretically and characterize it experimentally. The approach is especially relevant to emerging event-based cameras, since their electronics analytically calculate the temporal intensity changes above a prescribed contrast threshold~\cite{Gallego_TPAMI_2022, Cabriel_NP_2023}.

Let us consider a sequence of \(N\) speckle patterns illuminating a fluorescent sample. The \(n\)-th recorded fluorescence image is then noted \(S_n\).
Time-fluctuation images are obtained by calculating the difference between two consecutive fluorescence speckle images as
\begin{equation}
    D_n=S_{n+1}-S_n,\qquad n=1,\ldots,N-1.
    \label{eq:inter_pattern_difference}
\end{equation}
\(D_n\) can also be regarded as the discrete time-derivative of the speckle image sequence.

A hard-thresholding operator is then applied to $D_n$ sequences, defined as 
\begin{equation}
    \mathcal{T}_{\tau}[D]=
        \begin{cases}
            D, & |D| \geq \tau\\
            0, & |D| < \tau.
        \end{cases}
    \label{eq:threshold_operator}
\end{equation}
In practice, the threshold $\tau$ must be chosen according to the average intensity image $\langle S\rangle_N$, where $\langle \cdot \rangle_N$ denotes averaging over the image sequence. We thus define the relative thresholding value $\theta= \tau/  \left<S\right>_N$.

Based on these definitions, we consider two possible image generations $I_\theta$ and $J_\theta$ relying on a $L_1$-norm or a $L_2$-norm, respectively.
\begin{align}
I_\theta(\mathbf{r})=&\left\langle\left|\mathcal{T}_{\tau}\left(D_n\right)\right|\right\rangle_N
\label{eq:L1_metric}\\
J_\theta(\mathbf{r})=&\left\langle\left|\mathcal{T}_{\tau}\left(D_n\right)\right|^2\right\rangle_N^{1/2}
    \label{eq:L2_metric}
\end{align}
$I_\theta$ represents the mean absolute amplitude of the thresholded sequence of time-derivatives while \(J_\theta(\mathbf{r})\) corresponds to the root-mean-squared amplitude of the thresholded sequence of time-derivatives. 

With the mean speckle intensity normalized to unity, the mathematical modeling of speckle fluctuations induced by a single uniform fluorescent layer located at axial position \(z\) yields, for \(\theta>0\), the following expressions for \(I_\theta\) and \(J_\theta\) (Supplementary Information~S3.1):
\begin{align}
I_\theta= \frac{4}{\sqrt{\pi}\Gamma(n+1)} \left(\frac{n\theta}{2}\right)^{n+\frac12} K_{n+\frac12}\!\left(n\theta\right)
\label{eq:Itheta_bessel}\\
J_\theta^2 \simeq \frac{2}{n\sqrt{\pi}\Gamma(n+1)} \left(\frac{n\theta}{2}\right)^{n+\frac32} K_{n+\frac32}\!\left(n\theta\right).
\label{eq:Jtheta_bessel}
\end{align}
where \(\Gamma(\cdot)\) denotes the Euler gamma function, \(K_\nu\) the modified Bessel function of the second kind and where $n\propto [w(z)/w_0]^2$ stands for the number of excitation speckle grains in the imaging point spread function (PSF) at plane $z$, with, in the Gaussian approximation,
\begin{equation}
w(z)=w_0\left[1+\left(\frac{z}{z_{\mathrm{R}}}\right)^2\right]^{1/2},
\label{eq:PSF_width}
\end{equation}
\(w_0\) and \(w(z)\) being the transverse width of the imaging PSF at focal plane and at position~\(z\), respectively, and \(z_{\mathrm{R}}\) being the Rayleigh length. 

In the asymptotic regime (for large n-values typically obtained for $z\gg z_R$) we get (Supplementary Information~S3.2)
\begin{align}
I_\theta(z)\propto{}&\frac{z_R}{z}
\exp\left[-\alpha\frac{z^2}{z_R^2}\Psi(\theta)\right],
\label{eq:Itheta_general}\\
J_\theta(z)\propto{}&
\left[\frac{z_R}{z}\right]^{1/2}
\exp\left[-\alpha\frac{z^2}{2z_R^2}\Psi(\theta)\right].
\label{eq:Jtheta_general}
\end{align}
where $\alpha$ is a proportionality coefficient that depends on the exact PSF profile. 

In this asymptotic regime, the driving factor \(\Psi\) of the Gaussian z-profile in Eqs.~\eqref{eq:Itheta_general} and~\eqref{eq:Jtheta_general} is
\begin{equation}
\begin{aligned}
\Psi(\theta)={}&\sqrt{1+\theta^2}-1-\ln\left(\frac{1+\sqrt{1+\theta^2}}{2}\right).
\end{aligned}
\label{eq:rate_function}
\end{equation}
Note that Eqs.~\eqref{eq:Itheta_general} and~\eqref{eq:Jtheta_general} do not turn to sub-Lorentzian profiles for $\theta \sim 0$ because of the singular transition induced by the thresholding process. % non-zero $\theta$ values.
Consequently, the sectioning ability in thresholded random DSI is no longer driven by a power-law decay rate but by a Gaussian envelope, so drastically improving background suppression.

\begin{figure}[htb]
    \centering
    \includegraphics[width=\linewidth,height=0.55\textheight,keepaspectratio]{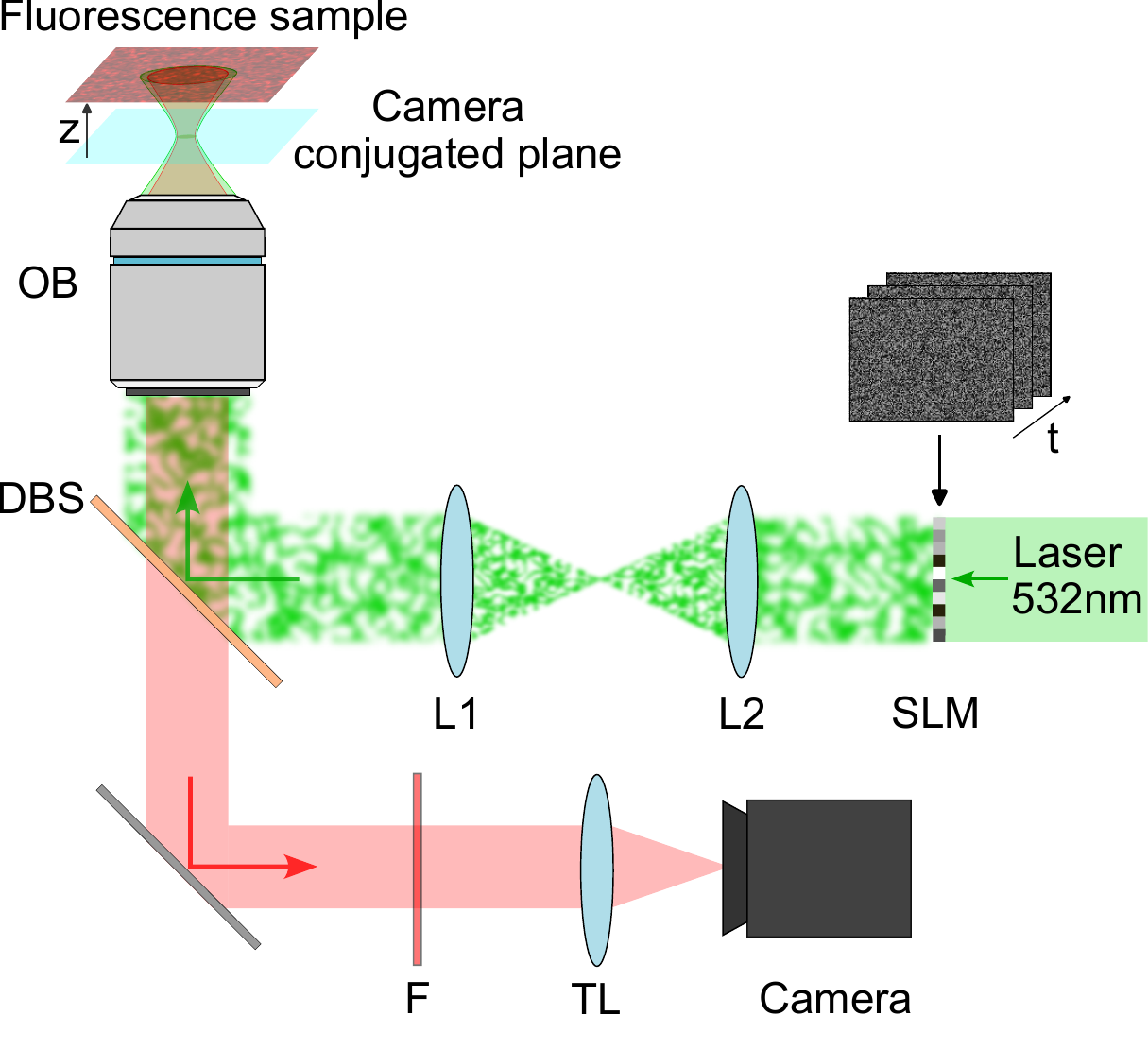}
    \caption{Principle of the dynamic speckle illumination experiment. A sequence of speckles generated by a spatial light modulator (SLM) excites a fluorescent sample through an objective lens (OB). Fluorescence light is collected onto a camera through a dichroic beam splitter (DBS), a bandpass filter (F) and a tube lens (TL).
    }
    \label{fig:principle}
\end{figure}

We next validate experimentally these theoretical results. 
The experimental setup is illustrated in Fig.~\ref{fig:principle}. A polarized continuous wave laser beam (\(\lambda = 532~\mathrm{nm}\)) is expanded and then directed onto a phase-only liquid-crystal-on-silicon spatial light modulator (LCOS-SLM, Hamamatsu X10468). The SLM is imaged to the back focal plane of the microscope objective and displays a sequence of random phase masks to realize dynamic speckle illumination at the sample plane. The modulated beam is directed through the illumination objective (Olympus \(\times20\), \(0.4\) NA or \(\times 40\), \(0.75\) NA). Because the excitation beam does not fully fill the objective back aperture, the effective illumination NA is measured to be $0.33$ and $0.67$ when using the \(20\times/0.4\) and the \(40\times/0.75\) objectives, respectively. 
The fluorescence emitted by the sample is collected by the same objective and imaged onto a camera (sCMOS, Teledyne Prime BSI Express) through a long-pass \(550~\mathrm{nm}\) dichroic beam splitter and a \(562/30~\mathrm{nm}\) band-pass emission filter.
The microscope objective can axially scan the sample along the $z$ axis thanks to a piezo scanning stage (Physik Instrumente P-721 PIFOC Piezo Flexure Objective Scanner). The same sequence of random phase masks is displayed onto the SLM for every axial position.

\begin{figure}[htb]
   \centering
    \includegraphics[width=\linewidth,height=0.55\textheight,keepaspectratio]{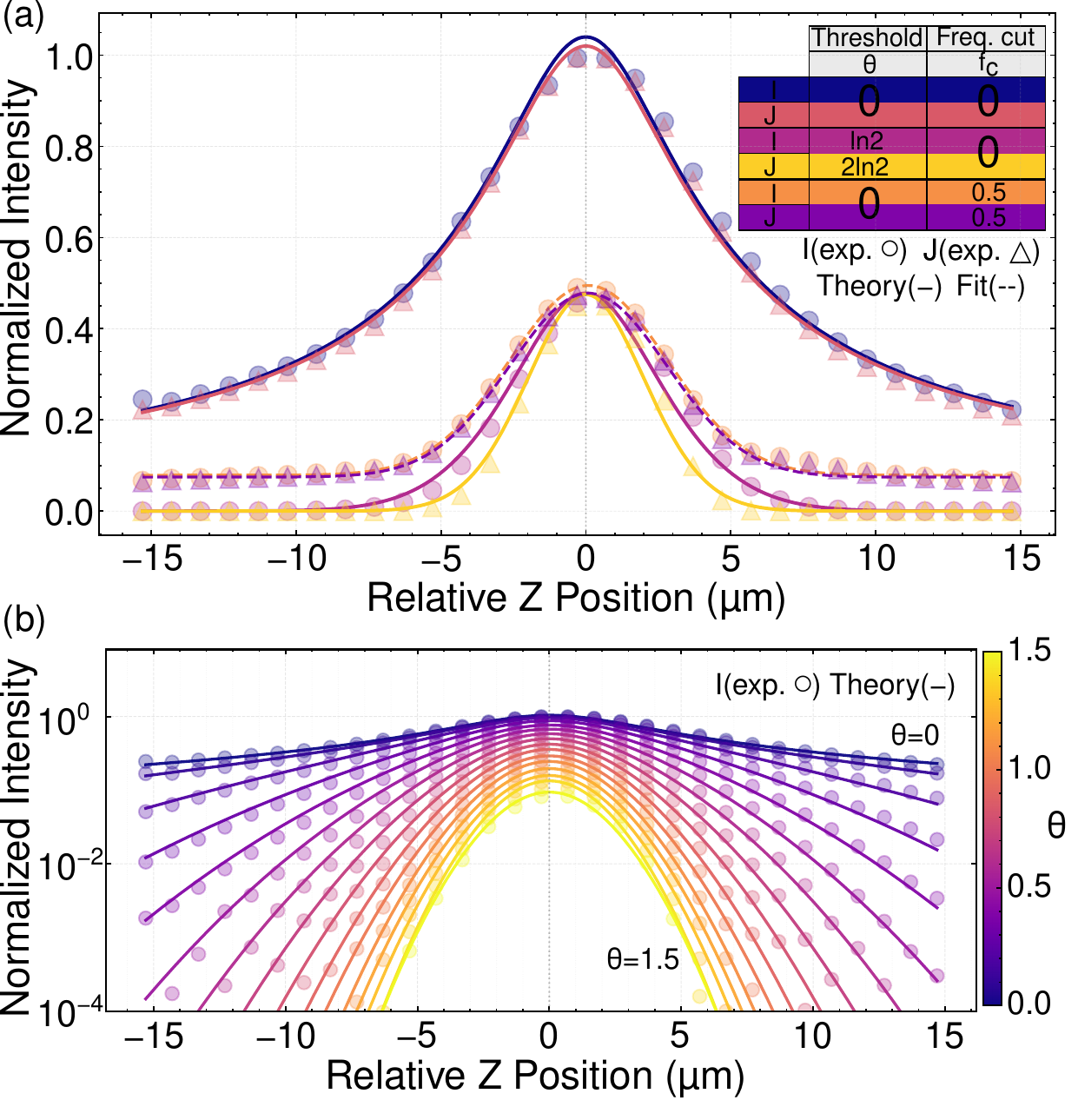}
    \caption{Axial sectioning of a thin fluorescent layer. (a) Experimental axial responses of $I$ and $J$ without thresholding or filtering ($I_0$ and $J_0$), with thresholding ($I_\theta$ and $J_\theta$), and with Fourier high-pass filtering ($f_c$: cutoff frequency). (b) Experimental axial responses \(I_\theta\) for threshold multiplier \(\theta\) from 0 to 1.5, displayed on a logarithmic intensity scale. The solid curve at \(\theta=0\) is the conventional DSI sub-Lorentzian fit, whereas those at \(\theta>0\) are fits obtained using Eq.~\eqref{eq:Itheta_bessel}. Over the range \(0.1\leq\theta\leq1.5\), the fitted PSF form factor \(\alpha\) ranges from 3.6 to 6.4 (see Eqs.~\eqref{eq:Itheta_general} and~\eqref{eq:Jtheta_general}). The corresponding experimental axial responses obtained with \(J_\theta\) are presented in the Supplementary Information.
    }
    \label{fig:F2figure}
\end{figure}

\begin{figure}[htb]
    \centering
    \includegraphics[width=\linewidth,height=0.55\textheight,keepaspectratio]{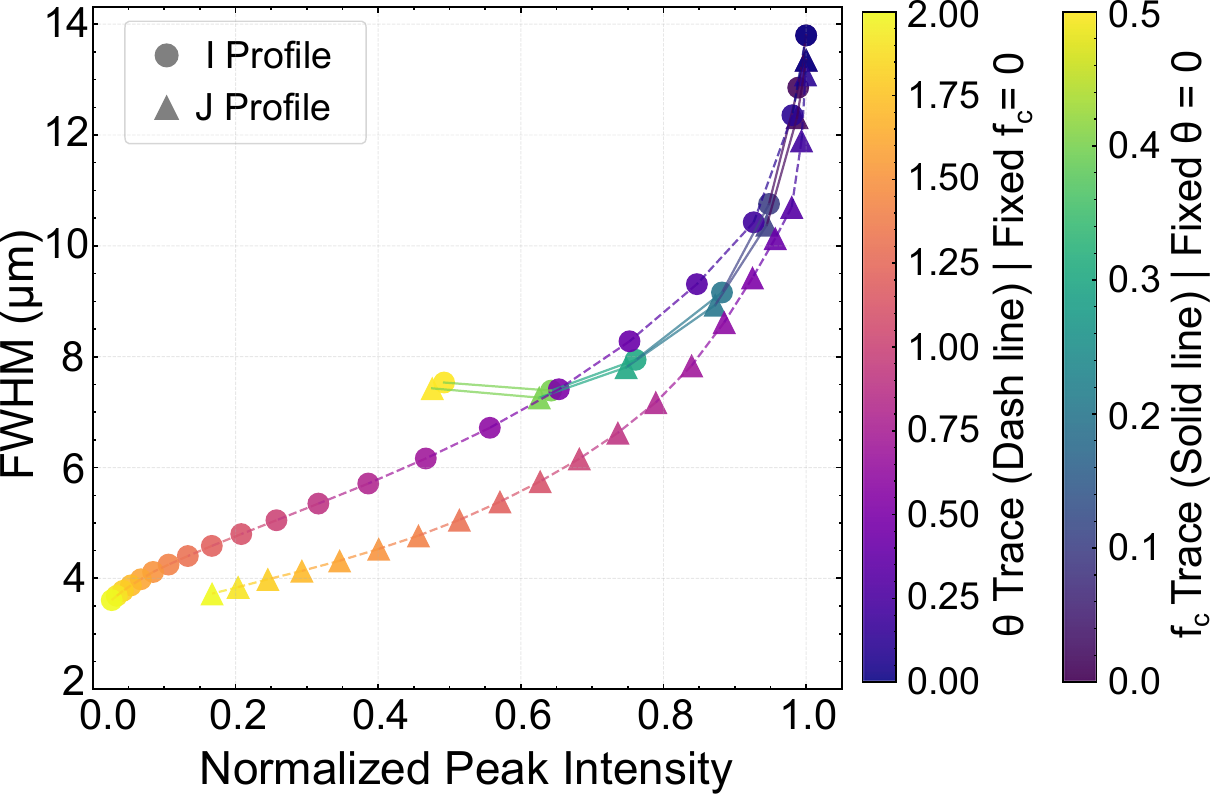}
    \caption{Experimental trade-off between axial sectioning capability (profile FWHM) and retained peak signal at focal plane using a thin fluorescent layer, as functions of the relative threshold $\theta$ or the Fourier high-pass cutoff frequency $f_c$.
    }
    \label{fig:F3FWHM}
\end{figure}
First, a custom-made thin and uniform fluorescent layer is used as a sample in order to characterize the axial sectioning profiles.
For every axial position $z$, $N=128$ fluorescence images are recorded using random illumination speckles. The number of illumination patterns impacts the statistical variance of the measured estimators but not their expected values~\cite{Han_PNAS_2026, Xing_OL_2025}. The average fluorescence image $\left<S({\bf r},z)\right>_N$ is obtained by computing the pixel-wise average of the image sequence, ${\bf r}$ standing for the transverse pixel coordinate. For every $z$ position, the local threshold is then determined as $\tau({\bf r},z) = \theta\left<S({\bf r},z)\right>_N$, with $\theta$ the user-defined relative threshold value. 
Figure~\ref{fig:F2figure}(a) shows the computed axial responses for both the $I$-metric and the $J$-metric, where the discrete markers represent the experimental data and solid lines are theoretical curves. As already known, without thresholding ($\theta=0$), both $I_0$ and $J_0$ exhibit sub-Lorentzian axial profiles. The thresholded responses $I_\theta$ and $J_{\theta^\prime}$ are also plotted for $\theta=\ln(2)$ and $\theta^\prime=2\ln(2)$ and compared with the theoretical model, showing good agreement with the predicted axial dependence. We chose these specific $\theta$ and $\theta^\prime$ values to theoretically yield a $50\%$-signal drop at focal plane for fully developed speckles (see Supplementary Information~S3.3). Experimental results yields good agreement with this expectation. The slight discrepancy can be attributed to the micron-sized thickness of the fluorescent layer and to the extent of camera pixels that modifies the fluorescence speckle statistics. 
Our data-thresholding method is compared to a Gaussian high-pass-filtering pre-processing step~\cite{Mertz_OL_2007}. For a frequency cut $f_c=0.5$ (normalized with respect to the imaging aperture), a $50\%$ peak-signal drop is equivalently obtained. Under these matched half-signal conditions, the spatially-filtered estimators provide a similar sectioning profile and extent, but non-zero far-defocus signal. The residual experimental background for large defocus is due to the intrinsic low-spatial frequency content of the fluorescent object: the slight signal inhomogeneity of our fluorescent layer sample is sufficient to degrade sectioning capability in this case. In contrast, data thresholding using $I_\theta$ and $J_\theta$ efficiently cancels out signal when the layer is far from the focus plane. 
Figure~\ref{fig:F2figure}(b) further examines the sectioning capabilities of $I_\theta$  on a logarithmic scale, for relative thresholds for $\theta$ ranging from $0$ to $1.5$. Experimental data points are fitted with Eq.~\eqref{eq:Itheta_bessel}, where the only free parameter is $\alpha$. These results illustrate that for non-zero $\theta$ values, the axial sectioning capability turns into a Gaussian profile. Similar results are obtained for the $J$-metric (see Supp. Fig.~S3).

In Figure~\ref{fig:F3FWHM}, we relate the sectioning capability -- the full width at half maximum (FWHM) of the profiles -- to the retained signal magnitude at the focal plane, using both pre-processing techniques: thresholding amplitude or spatial filtering. 
When increasing either the relative threshold multiplier $\theta$ or the Fourier cutoff frequency $f_c$, improved axial responses are obtained while the retained signal decreases. Similar trends are obtained for either techniques with a strongly non-linear behavior that enables significant out-of-focus sectioning performances for limited on-focus signal reduction.
Note that the $\sim\times 3.5$ reduction observed in the FWHM for large $\theta$ values are obtained for a single fluorescent plane and cannot be trivially interpreted as an axial resolution improvement of the same amount. Because of the non-linear nature of the thresholding post-processing step, the imaging response cannot be described by a mere convolution with a fixed kernel, and the effective axial resolution depends both on the single-plane FWHM and the relative amplitude of nearby point sources.

\begin{figure}[htb]
    \centering
    \includegraphics[width=\linewidth,height=0.55\textheight,keepaspectratio]{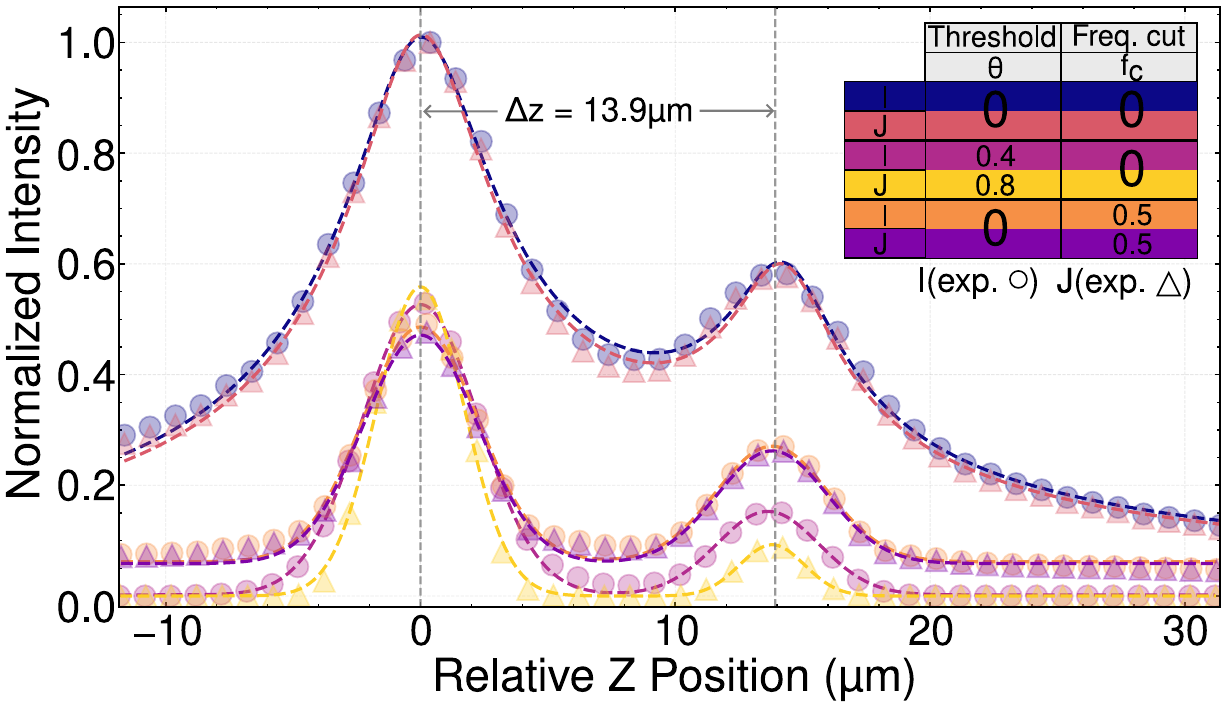}
    \caption{Experimental axial responses of two nearby thin uniform fluorescent layers separated by $13.9~\mu\mathrm{m}$. The $I$ and $J$ responses are with and without data-thresholding or high-pass spatial filtering. Solid lines are phenomenological fits using dual sub-Lorentzian profiles for the unthresholded and unfiltered responses, and dual-Gaussian profiles for the thresholded and Fourier high-pass-filtered responses. For the spatial-filtering case, an offset was added. 
    }
    
    \label{fig:F4DualLayers}
\end{figure}

Therefore, we next consider a sample made of two thin and uniform fluorescent layers of similar brightnesses separated by approximately $13.9~\mu\mathrm{m}$ to experimentally characterize the ability of the different techniques to improve the axial resolution.
Figure~\ref{fig:F4DualLayers} shows the axial signal obtained from this sample, using the same acquisition and processing procedure as for the single-layer measurements. 
Using $\theta=0.4$ for $I_\theta$ and $\theta^\prime=0.8$ for $J_{\theta^\prime}$, we get a $\simeq50\%$ reduction in the most intense plane. 
In contrast, the magnitude of the plane between the two fluorescent layers ($z=8~\mu\mathrm{m}$) is decreased by a factor $~\simeq 4$ because of the contribution of the intense heavy-tailed nearby sub-Lorentzian signal generated by the more intense plane, but also to the non-linear nature of the process. The relative amplitudes of the two peaks are thus not preserved. 
The unthresholded responses exhibit two broad axial peaks with a substantial inter-peak background. Fourier high-pass filtering narrows the two responses but retains a significant residual background between them. In contrast, the thresholded $I_\theta$ and particularly $J_\theta$ responses show a lower inter-peak background and stronger axial separation. 

\begin{figure}[htb]
    \centering
    \includegraphics[width=\linewidth,height=0.55\textheight,keepaspectratio]{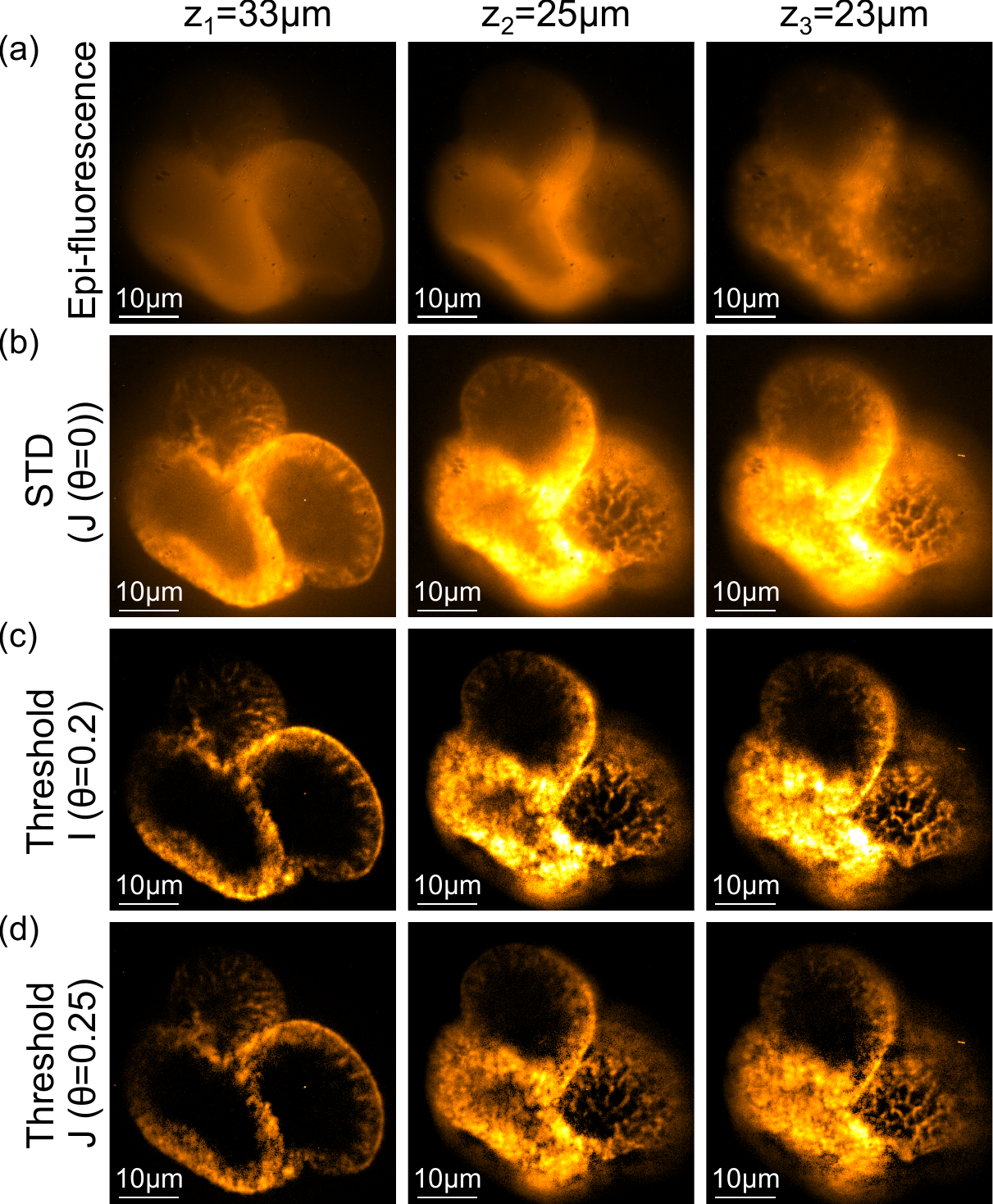}
    \caption{Optical sectioning of a fluorescent pollen grain at three representative axial positions. (a) Epi-fluorescence image, obtained by averaging the raw speckle images. (b) Standard-deviation (STD) reconstruction $J_0$ as in Ref.~\cite{Mertz_OL_2005}. (c,d) Reconstructions obtained with the proposed $I_\theta$ and $J_\theta^\prime$ estimators using $\theta=0.2$ and $\theta^\prime=0.25 $, respectively. See visualization~1 and~2.
    }
    \label{fig:F5Pollen}
\end{figure}

Finally, we illustrate in Figure~\ref{fig:F5Pollen} the performances of our approach using a fluorescent pollen grain whose 3D morphology and fine exine structures make it a convenient specimen for assessing optical sectioning ~\cite{Fu_OL_2022,Qian_SR_2015}. For 3D imaging, the sample was scanned axially with a $1~\mu\mathrm{m}$ step using the same acquisition and processing procedure as in the previous experiments. The relative threshold ($\theta=0.2$ and $\theta^\prime=0.25$) values were empirically chosen from visual inspection, in order to balance background suppression and fine structures preservation (see Supplementary Information~S5). Compared with epi-fluorescence imaging, the standard deviation $J_0$ reconstruction already improves sectioning but retains noticeable out-of-focus haze. At $z_1$, the thresholded estimators -- even for rather low threshold value -- efficiently suppress the diffuse background while preserving structural boundaries and fine edge features. At $z_2$ and $z_3$, structures near the selected focal plane are more clearly localized, while the contribution from neighboring axial planes is attenuated. In particular, $J_\theta$ provides the strongest background suppression, consistent with the planar-sample measurements.

In conclusion, amplitude thresholding of inter-pattern fluorescence fluctuations changes the slowly decaying axial response of DSI into a faster Gaussian profile. This provides improved optical sectioning without modifying the optical setup.

\section*{Funding}
China Scholarship Council (202508070036), Agence Nationale de la Recherche (ANR-24-CE42-1853), European Research Council (101052911).

\section*{Disclosures}
The authors declare no conflicts of interest.

\section*{Data availability}
Data underlying the results presented in this Letter may be obtained from the authors upon reasonable request.

\section*{Supplemental document}
See Supplement 1 for supporting content.

% Full references, in order of citation. This replaces the journal's
% abbreviated list plus its separate full-reference list.
\bibliographystyle{unsrtnat}
\bibliography{references}

\end{document}